\documentclass[final,5p,times,twocolumn]{elsarticle}
\usepackage{amsmath}
\usepackage{amssymb}
\usepackage{graphicx}
\usepackage{xcolor}
\usepackage{booktabs}
\usepackage{float}
\usepackage{enumitem}
\usepackage{placeins}
\usepackage[colorlinks,citecolor=blue,urlcolor=blue,linkcolor=blue]{hyperref}

\graphicspath{{figs/}}
\journal{Astroparticle Physics}

\newcommand{\Etrue}{E_{\mathrm{true}}}
\newcommand{\Emc}{E_{\mathrm{MC}}}
\newcommand{\Efd}{\hat{E}_{\mathrm{FD}}}
\newcommand{\Esd}{\hat{E}_{\mathrm{SD}}}
\newcommand{\xfd}{\hat{x}_{\mathrm{FD}}}
\newcommand{\xsd}{\hat{x}_{\mathrm{SD}}}
\newcommand{\sfd}{\sigma_{\mathrm{FD}}}
\newcommand{\mufd}{\mu_{\mathrm{FD}}}
\newcommand{\musd}{\mu_{\mathrm{SD}}}
\newcommand{\sigsd}{\sigma_{\mathrm{SD}}}

\newcommand{\Nn}{\mathcal{N}}

\newcommand{\Psel}{P_{\mathrm{sel}}}
\newcommand{\ppop}{p_{\mathrm{pop}}}

\begin{document}

\begin{frontmatter}

\title{Bayesian energy cross-calibration in hybrid air-shower observatories}

\makeatletter
\def\thefnote{\ensuremath{\ifcase\value{fnote}\or\ast\or\dagger\or\ddagger\fi}}
\makeatother
\author[ASIOP]{Anton Prosekin\fnref{fnAP}}
\author[ASIOP]{Anatoli Fedynitch\fnref{fnAF}}
\author[ASIOP]{Kozo Fujisue\fnref{fnKF}}

\fntext[fnAP]{antonpr@sinica.edu.tw}
\fntext[fnAF]{anatoli@sinica.edu.tw}
\fntext[fnKF]{kfujisue@sinica.edu.tw}

\address[ASIOP]{Institute of Physics, Academia Sinica,
Taipei City, 115201, Taiwan}

\begin{abstract}
In hybrid air-shower observatories, the energy scale of one detector is
calibrated against another detector with showers that both detectors observe. A
direct fit between the energies measured by the two detectors gives a
biased calibration, because both measurements scatter around the unknown
true energies of the showers and the showers are selected with cuts on the
measured energies. This work presents a Bayesian hierarchical model that
includes the detector responses, their dependence on the primary mass, the
energy distribution of the showers and the event selection. The model
infers the calibration function together with the true energy of each
shower. The result is a joint posterior of the calibration and the other
model parameters, which can be used to propagate the calibration
uncertainty into later analyses. The model is tested on simulated data for a
fluorescence and
a surface detector with a realistic response that depends on energy and primary
mass. The
calibration is recovered with nominal coverage for one primary species, and
for a mixture of two species if the composition is constrained externally. Tests
with simplified models show
that the event selection, the mass dependence and the energy distribution
of the showers are essential for an unbiased calibration, while a Gaussian
approximation of the surface detector response gives nearly the same
calibration. The method is not specific to fluorescence and surface detectors,
and other detectors can be included through their response functions.
 \end{abstract}


\end{frontmatter}

\section{Introduction}
\label{sec:intro}

A cosmic-ray air shower can be observed by several detectors at the same
time. The detectors reconstruct the primary energy from distinct
observables, which leads to different energy scales and systematic
uncertainties. If all detectors observed every shower, their measurements could
be combined in one likelihood \cite{Leszczynska2023ICRC}, which would
improve the energy resolution and partly separate the systematic
uncertainties. In practice, the detectors differ in duty cycle. Analyses
that need many showers therefore use the detector with the larger duty
cycle and cross-calibrate it against a detector with a smaller systematic
uncertainty, using the showers that both observe.

Hybrid observatories for ultra-high-energy cosmic rays, such as the
Telescope Array and the Pierre Auger Observatory, combine a fluorescence
detector (FD) and a surface detector (SD) \cite{Kawai2008TA,Aab2015Auger}.
The SD operates continuously, and the FD only during clear moonless nights.
The FD energy estimate is nearly calorimetric, while the shower size
measured by the SD for a given primary energy depends on the primary mass
and on the depth of shower maximum. If the shower size is converted to
energy with air-shower simulations, the SD energy also depends on the
hadronic interaction models and other details of the simulation. For these
reasons, the SD is calibrated against the FD with hybrid events observed by
both detectors.

The Telescope Array obtains the SD energies from simulations and rescales
them by a constant factor to match the FD energies of hybrid events
\cite{AbuZayyad2013TAspectrum,Ivanov2014CORSIKA}. The Pierre Auger
Observatory fits a power law between its shower-size estimator and the FD
energy, with a likelihood that includes the resolutions of both detectors
and the energy threshold \cite{Dembinski2016,Auger2020spectrumPRD}. In both
cases, the calibration is applied to the SD events as a fixed relation with
energy independent uncertainty.

This work presents a Bayesian hierarchical model of the hybrid
measurements. The model includes the mass dependent responses of both
detectors, the event selection, and the distribution of the true energies
of the hybrid events. The true energy of each event is an unknown latent
variable, inferred together with the calibration coefficients and the
other parameters, such as the FD resolution and, for a mixed sample, the
mass fractions. Further detectors that observe the same showers can be added to
the model with their own responses.
Without these components, a direct fit between the
measured energies of hybrid events is biased, because both measurements
scatter around the true energies \cite{Fuller1987,Carroll2006} and the events
are selected with cuts on
the measured energies \cite{Dembinski2016}.

The result is a joint posterior of all these parameters. It gives an energy
dependent uncertainty of the calibration and its correlations with the
other parameters, for example with the mass composition. Later analyses of the
SD data can propagate this uncertainty either by using posterior draws of the
calibration or by incorporating the calibration likelihood directly into the
likelihood used in the SD data analysis.

The rest of the paper is organized as follows. Section~\ref{sec:responses}
introduces the detector responses and the calibration function, and
Section~\ref{sec:model} introduces the statistical model.
Sections~\ref{sec:example1}
and~\ref{sec:example2} test the model on simulated hybrid data with one and
two primary species, for which the true calibration is known.
Section~\ref{sec:example1} also compares the model with simplified fits to show
which model components are needed for an unbiased calibration.
Section~\ref{sec:discussion} discusses the results and possible extensions
of the method.
 \section{Parameterizations of the detector responses and the energy
 calibration}
\label{sec:responses}

\begin{figure*}[tp]
  \centering
  \includegraphics[width=\textwidth]{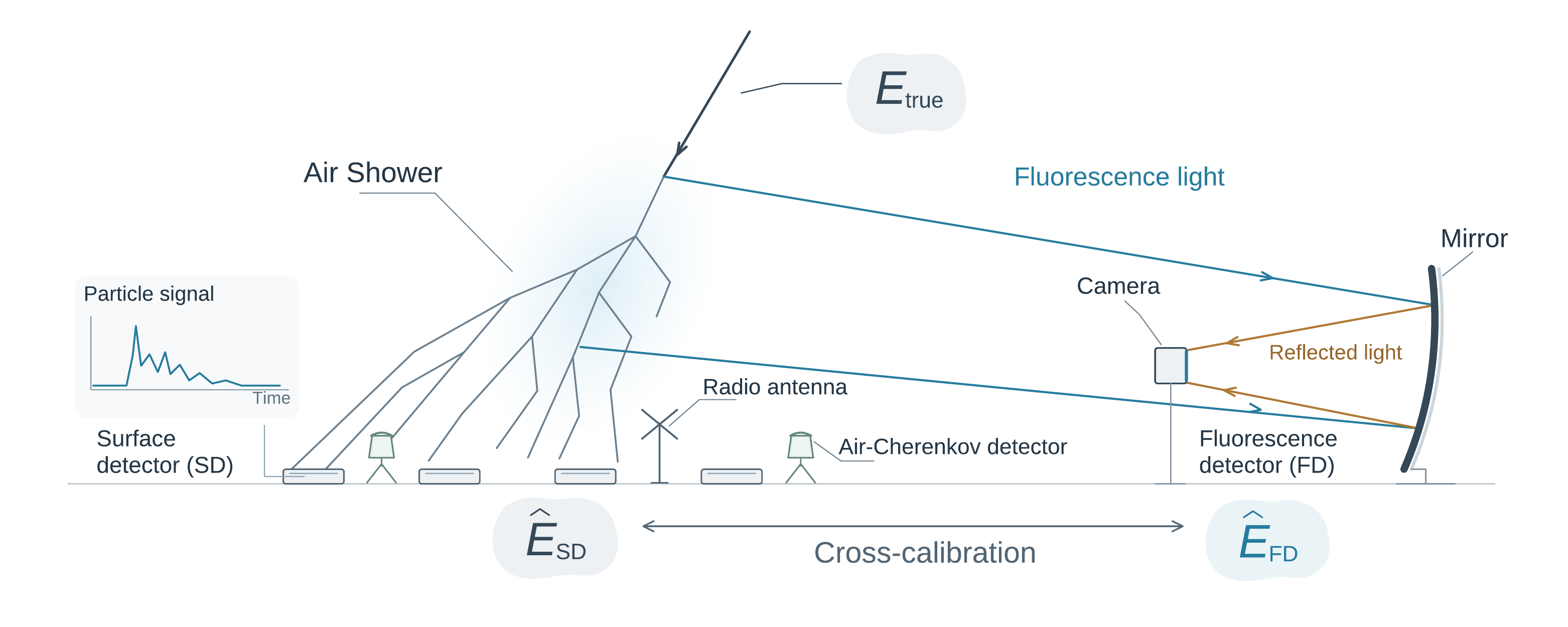}
  \caption{An air shower observed by a hybrid observatory.
  The surface detector (SD) samples the shower particles at ground level and
  gives the energy estimate \(\Esd\). The fluorescence detector (FD) records
  the longitudinal shower profile and gives \(\Efd\). Both estimate the true
  energy \(\Etrue\), through which the cross-calibration relates them. Radio
  antennas and air-Cherenkov detectors, also drawn, would add further estimates
  of \(\Etrue\).}
  \label{fig:observatory}
\end{figure*}

A shower with true energy \(E\) gives the two energy estimates \(\Efd\) and
\(\Esd\). Figure~\ref{fig:observatory} shows how the two detectors observe the
same
air shower. We use the logarithmic energy
\(x\equiv\lg E\equiv\log_{10}(E/\mathrm{EeV})\). In this variable, the detector
responses change slowly with energy, and a multiplicative error becomes
additive, so that a log-normal distribution in energy is a Gaussian distribution
in \(x\).

The FD response is modeled as a Gaussian distribution in \(x\),
\begin{equation}
  \xfd \mid x \sim \Nn(x+\mufd(x),\,\sfd).
  \label{eq:fd_response}
\end{equation}
Its mean is the true energy shifted by the FD bias \(\mufd(x)\), and its
standard deviation is the FD resolution \(\sfd\). The bias is taken from the FD
simulation and is kept fixed, so that the FD defines the energy scale. A free FD
bias cannot be separated
from the calibration with hybrid data (\ref{app:selection}). Therefore, the
absolute FD energy scale and its systematic uncertainty are not part of the
model. In general, the resolution \(\sfd(x;\theta_{\mathrm{FD}})\) depends on
energy and a set of detector parameters \(\theta_{\mathrm{FD}}\). In this study,
the resolution is one constant, \(\theta_{\mathrm{FD}}=\sfd\), which is a free
parameter of the fit.

The SD response is obtained from air shower and detector simulations and is
therefore a function of the simulated energy \(y=\lg\Emc\). We describe it by
the distribution \(K(r\mid y)\) of the residual \(r=\xsd-y\) at each \(y\),
i.e.\ of the difference between the reconstructed and the simulated logarithmic
SD energy. In the simplest case, this is a Gaussian with an energy-dependent
bias
\(\musd(y)\) and resolution \(\sigsd(y)\),
\begin{equation}
  r \mid y \sim \Nn\!\left(\musd(y),\,\sigsd(y)\right),
  \label{eq:sd_residual}
\end{equation}
where both functions are estimated from simulated showers. Any other residual
distribution can be used in the same way, provided that its parameters are
smooth functions of \(y\) and its density can be evaluated,
e.g.\ a Gaussian
mixture or a Student-\(t\) distribution. The SD response used to generate
the simulated data for this study has moderate tails and a skewness that changes
sign with energy, as expected for a real surface array (\ref{app:synthetic}).
The fits use
the same residual distribution \(K\) with which the data are
generated, so that the SD response is known exactly. A Gaussian distribution
with the
first two moments of this
response gives nearly the same calibration, but it shifts the inferred
composition of a mixed sample (Section~\ref{sec:example2} and
\ref{app:validation}).

The SD response also depends on the primary mass. If the response
\(K_m(r\mid y)\) of each species \(m\) is known from simulation and the
mass fraction is \(f_m(x)\), the response of the mixed sample is
\begin{equation}
  p(\xsd \mid x) = \sum_m f_m(x)\,K_m\!\left(\xsd-y \mid y\right).
  \label{eq:mass_mixture}
\end{equation}
If the FD response also depends on the species, each term of the sum contains
the product of the FD and SD responses of species \(m\), because both detectors
observe the same primary and their residuals are independent for a given energy
(Section~\ref{sec:model}).

The simulated SD response is computed for assumed primary species and hadronic
interaction models, which can differ from those of the real showers. The
simulated SD energy scale therefore needs a correction. The hybrid data
determine the SD energy scale relative to the FD energy scale. We correct only
the energy scale and take the resolution and the shape of the response from the
simulation. The correction is a function
\(g\) that gives the simulated energy at which the SD response is evaluated
for a shower with true energy \(x\),
\begin{equation}
  y = g(x).
  \label{eq:g_definition}
\end{equation}
When \(g\) changes, the SD bias and resolution are both shifted along the
simulated response.

The simplest calibration is a constant offset, \(g(x)=x+c\). This corresponds to
multiplying the reconstructed SD energies by the constant factor \(10^{-c}\), as
in the energy scale correction used by the Telescope Array
\cite{AbuZayyad2013TAspectrum,Ivanov2014CORSIKA}. A linear function allows
the scale to change with energy. In this work, we use the quadratic function
\begin{equation}
  g(x; a, b, c) = a x^2 + (1+b)\,x + c.
  \label{eq:g_quadratic}
\end{equation}
The energy-scale correction is \(g(x)-x=ax^2+bx+c\), i.e.\ \(c\) is its
value at 1\,EeV, \(b\) its slope at this energy and \(2a\) its curvature.
In an
application, the order can be chosen with the data (Section~\ref{sec:model}).
 \section{The hierarchical model}
\label{sec:model}

\begin{figure}[tbp]
  \centering
  \includegraphics[width=\columnwidth]{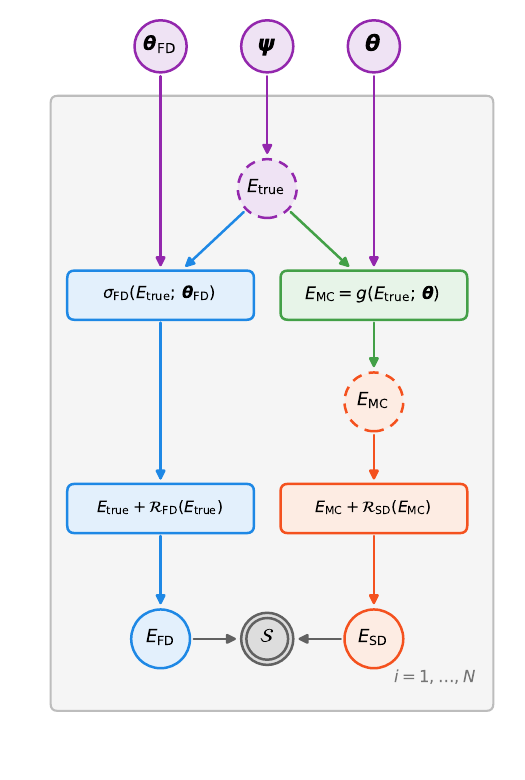}
  \caption{Plate diagram of the hierarchical model. Solid circles on top are the
  shared parameters: the FD parameters \(\theta_{\mathrm{FD}}\) (in this
  study only the FD resolution, \(\theta_{\mathrm{FD}}=\sfd\)), the
  population parameters \(\psi\) and the calibration \(\theta\). Inside
  the plate, each of the \(N\) events has a latent true energy (dashed) and
  an FD branch with the response \(\mathcal{R}_{\mathrm{FD}}\). In the SD
  branch, the calibration function maps the true energy to the simulated
  energy \(\Emc\), at which the SD response \(\mathcal{R}_{\mathrm{SD}}\) is
  evaluated. The selection \(\mathcal{S}\) (double ring) acts on the
  measured energies \(\Efd\) and \(\Esd\).}
  \label{fig:model_diagram}
\end{figure}

Figure~\ref{fig:model_diagram} shows the hierarchical model of the hybrid
measurements. The parameters shared by all events are the calibration parameters
\(\theta=(a,b,c)\), the FD resolution \(\theta_{\mathrm{FD}}=\sfd\) and the
population parameters \(\psi=(\xi,\omega,\alpha)\), which describe the
distribution of the true energies of the selected events,
Eq.~(\ref{eq:population}). Each of the \(N\) selected events has a latent
true energy \(x_i\), and two branches connect it with the measured
energies. The FD
branch is the response of Eq.~(\ref{eq:fd_response}). In the SD branch,
the simulated SD response is evaluated at \(g(x_i)\).

The residuals of both detectors contain the fluctuations of the shower
development, which can be correlated between the detectors, and the
sampling and reconstruction fluctuations of each detector, which are
independent. We neglect the correlations between the FD and SD measurements of
the same shower and assume that the two residuals are independent for a given
true energy. This holds by construction in our simulated data, but its accuracy
for real detectors depends on
the magnitude of the neglected correlations. The likelihood of the two
measurements of
event \(i\) then factorizes into the two branches,
\begin{equation}
  \begin{split}
    \ell_i(x_i) = {}& \Nn\!\left(\hat{x}_{\mathrm{FD},i}\mid
      x_i+\mufd(x_i),\sfd\right) \\
    & \times K\!\left(\hat{x}_{\mathrm{SD},i}-g(x_i)\mid g(x_i)\right),
  \end{split}
  \label{eq:event_density}
\end{equation}
where \(K\) is the SD residual distribution defined in
Section~\ref{sec:responses}.

Since the events are not uniformly distributed in energy, the model also
contains the distribution of their true energies. We model the
distribution of true energies of the selected events using a skew-normal
distribution \cite{Azzalini2005},
\begin{equation}
  \ppop(x\mid\xi,\omega,\alpha)
  = \frac{2}{\omega}\,\phi\!\left(\frac{x-\xi}{\omega}\right)
    \Phi\!\left(\alpha\,\frac{x-\xi}{\omega}\right),
  \label{eq:population}
\end{equation}
where \(\phi\) and \(\Phi\) are the probability density function and the
cumulative distribution function of the standard normal distribution,
respectively. This distribution has approximately the shape
that results from the falling spectrum and the detection threshold. In the
likelihood of Eq.~(\ref{eq:complete_likelihood}), \(\ppop\) multiplies the
likelihood of each event. We call this factor the population term. Due to the
measurement
fluctuations, more events migrate from densely populated energies to
sparsely populated ones than in the opposite direction. The population
term accounts for this asymmetry, and the calibration stays unbiased when
both
measurements have a finite resolution (Section~\ref{sec:example1}).

Low-energy events are often removed from an analysis with a cut on the
reconstructed energy, because their reconstruction is less reliable and can
have biases that are not reproduced by the simulation. If such a cut is applied,
it enters the model through the probability
\(\Psel(x)\) that an event with true energy \(x\) passes the cut. With the
region \(\mathcal{S}\) of the \((\xfd,\xsd)\) plane that passes the cut,
\begin{equation}
  \begin{split}
    \Psel(x) = \iint_{\mathcal{S}}
    \Nn\!\left(\hat{x}_{\mathrm{FD}}\mid x+\mufd(x),\sfd\right)\,
    K\!\left(\hat{x}_{\mathrm{SD}}-g(x)\mid g(x)\right) \\
    \times\, d\hat{x}_{\mathrm{FD}}\,d\hat{x}_{\mathrm{SD}}.
  \end{split}
  \label{eq:selection_probability}
\end{equation}
For the Gaussian residual and a lower cut on the SD energy, \(\Psel\) is
 the integral of the
Gaussian density above the threshold, given in Eq.~(\ref{eq:sd_selection}).
For a lower cut on the FD energy or a linear cut in the
\((\xfd,\xsd)\) plane, it also has a closed form (\ref{app:selection}).

With the population term and the selection probability, the likelihood of
the \(N\)
selected events is
\begin{equation}
  \mathcal{L} = \prod_{i=1}^{N}
  \ppop(x_i\mid\psi)\,\frac{\ell_i(x_i)}{\Psel(x_i)},
  \label{eq:complete_likelihood}
\end{equation}
with \(\Psel=1\) if no cut is applied.

The priors are given in \ref{app:implementation}. The calibration
coefficients
have Gaussian priors, and the priors of the FD resolution
and the population
parameters are scaled to the standard deviation of the
measured FD energies.

The posterior is sampled with the No-U-Turn sampler of Stan
\cite{Carpenter2017Stan,HoffmanGelman2014}, with the latent energies as
parameters. A maximum-likelihood fit has to integrate over the true energy of
each event at every evaluation of the likelihood. Sampling the latent energies
avoids these integrals, since the draws of the shared parameters then follow
their marginal posterior. An additional response component or a second latent
quantity per event can therefore be added to the Stan model as another
parameter. The calibration is sampled in coefficients that are
orthogonalized on the sample, and each draw is transformed back to
\((a,b,c)\) (\ref{app:implementation}). With the sampler settings of
\ref{app:implementation}, four chains with 1000 warm-up and 1000 sampling
iterations take about 30 minutes for 1500 events of one species with one
processor core per chain, and about 50 minutes for two species. With the
Gaussian residual, the fits are about 25 to 30\% faster.

\begin{figure}[tbp]
  \centering
  \includegraphics[width=\columnwidth]{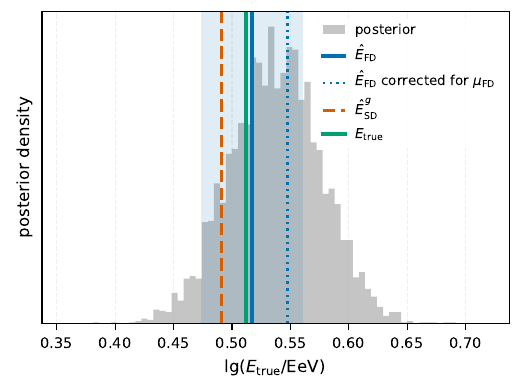}
  \caption{Posterior of the true energy of one event of Example 1. Vertical
  lines mark the measured FD energy with the FD resolution as a band, the FD
  energy corrected for the known FD bias, the SD energy
  \(\hat{E}_{\mathrm{SD}}^{\,g}\) converted to the true energy with the mean SD
  response and the posterior median of the calibration function
  (Section~\ref{sec:event_energies}), and the true energy.}
  \label{fig:ex1_one_event}
\end{figure}

Because the latent energies are sampled, the fit also gives the posterior of the
true energy of each event (Fig.~\ref{fig:ex1_one_event}). It combines the FD and
the
SD measurement of the event, so the posterior is narrower than the FD and the SD
resolution, and it is on the FD energy scale.

The order of the calibration function is a modeling choice that can be
informed by the data. We compare the constant, linear and quadratic
functions using the leave-one-out predictive density of the hybrid events
\cite{Vehtari2017LOO}. For this, the latent energy of each omitted event is
integrated over the fitted population (\ref{app:implementation}). We call a term
resolved by the data if adding it increases the leave-one-out log predictive
density, summed over the events, by more than twice the standard error of this
increase. The standard error is estimated from the spread of the per-event
differences \cite{Vehtari2017LOO}. As shown in Section~\ref{sec:example1}, a
term that
is not resolved in this sense can still be important for the coverage at
the ends of the energy range. We therefore fit one order more than the
data resolve, at the cost of a wider band (Section~\ref{sec:order}).
 \section{Example 1: one primary species}
\label{sec:example1}

\begin{figure}[tbp]
  \centering
  \includegraphics[width=\columnwidth]{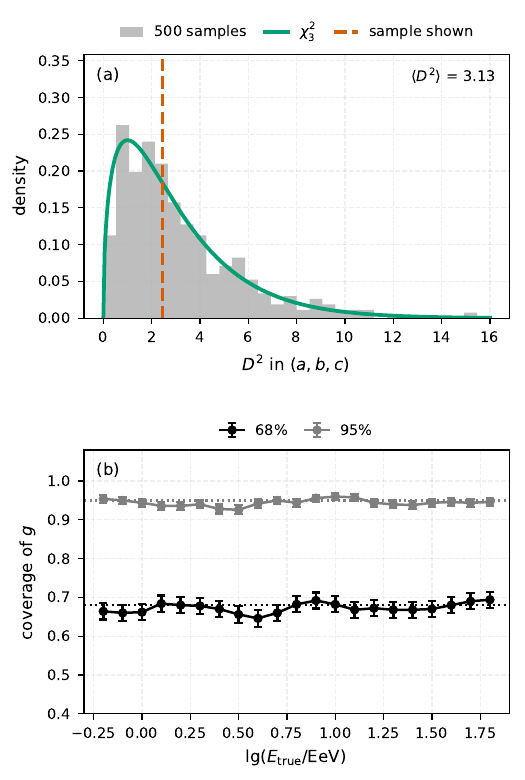}
  \caption{Example 1 over 500 samples of 1500 events. (a) Distribution of the
  Mahalanobis distance \(D^2\) between the coefficient posterior and the true
  values, Eq.~(\ref{eq:d2}), the \(\chi^2_3\) density expected for a Gaussian
  posterior of correct width and the sample of Fig.~\ref{fig:ex1_corner}
  (dashed).
  The panel gives the mean \(\langle D^2\rangle\) over the 500 samples, and
  6.0\% of the samples lie above the 95\% point of \(\chi^2_3\).
  (b) Fraction of samples whose 68\% and 95\% bands contain the injected
  calibration function at each true energy with binomial errors. Dotted lines
  mark the nominal levels.}
  \label{fig:ex1_coverage}
\end{figure}

\begin{figure*}[tp]
  \centering
  \includegraphics[width=\textwidth]{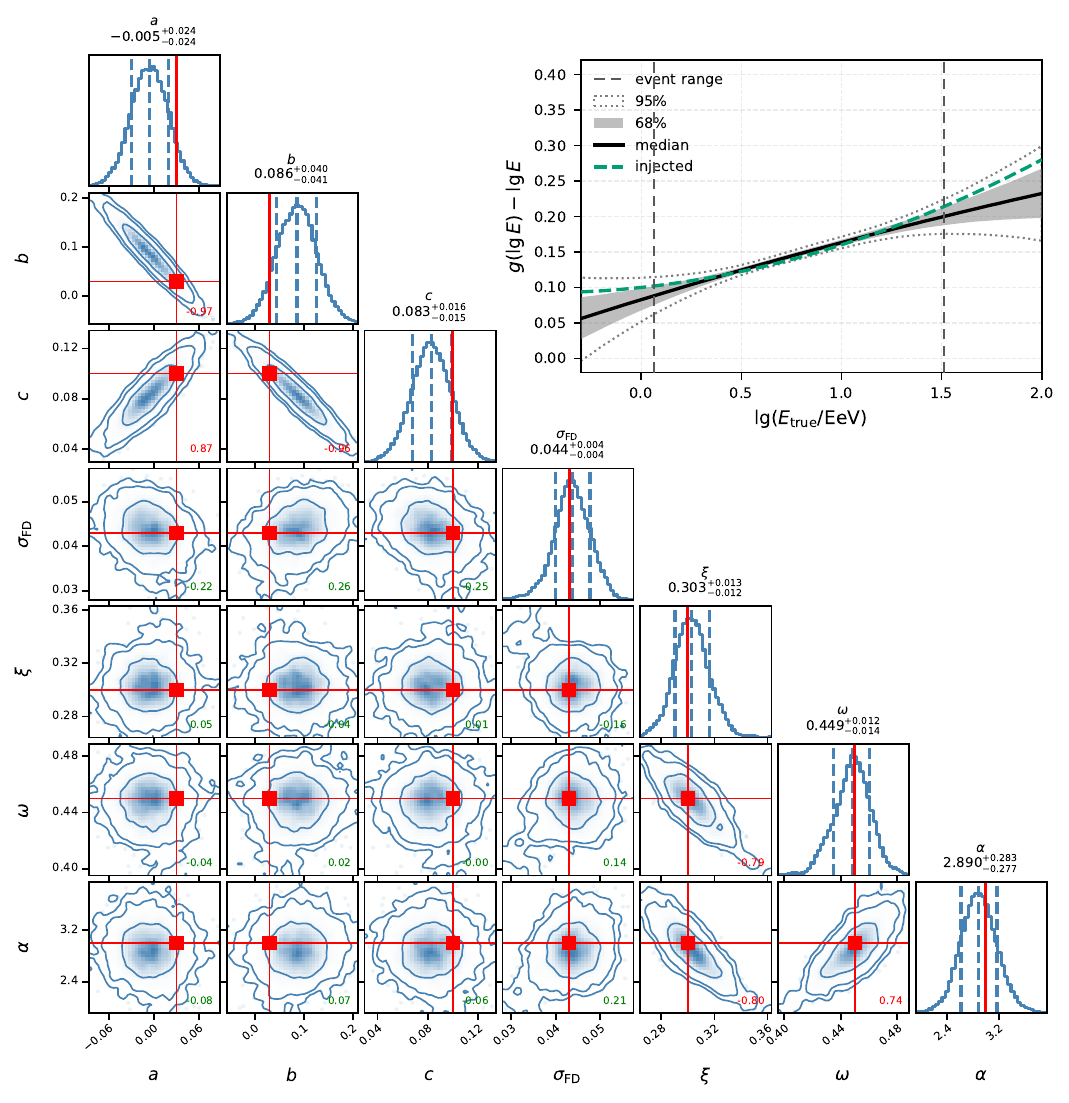}
  \caption{Joint posterior of the shared parameters for one
  sample of 1500 hybrid events of Example 1, the sample at the median of the
  \(D^2\) distribution of Fig.~\ref{fig:ex1_coverage}a. Contours enclose
  68\%, 95\% and 99\% probability. Red lines and squares mark the injected
  values. Dashed lines and the titles above the diagonal panels give the
  marginal medians and
  central 68\% intervals, and the number in each panel is the correlation
  coefficient. The inset shows the energy-scale correction \(g(x)-x\) for
  the same draws, with its median (solid), 68\% band (filled) and 95\% band
  (dotted), the injected
  function (dashed) and the edges of the energy range covered by the events
  (vertical lines).}
  \label{fig:ex1_corner}
\end{figure*}

Simulated hybrid samples are generated for a known calibration function with
the detector responses of \ref{app:synthetic} and are then fitted with the
model of Section~\ref{sec:model}. The FD has a resolution of 10\% in energy
and a small known bias. The SD has a non-linear bias, an energy dependent
resolution and a skewness that changes sign with energy
(Fig.~\ref{fig:detector_responses}). The injected calibration is
\((a,b,c)=(0.03,0.03,0.10)\), and each sample contains \(N=1500\) events
(\ref{app:synthetic}).

\subsection{One sample}

Figure~\ref{fig:ex1_corner} shows the posterior for one sample. To show a
typical
sample, we chose the one at the median of the squared Mahalanobis distance
\(D^2\) of Eq.~(\ref{eq:d2}) between the posterior mean of the calibration
coefficients and their true
values among
the 500 samples of the coverage test (Fig.~\ref{fig:ex1_coverage}a). The
coefficients are strongly correlated, because
over the energy range of the events a change of one coefficient can be
compensated by the others. The orthogonal coefficients of
\ref{app:implementation} describe the same function and are much less
correlated. As a result of these strong correlations, in this
sample all three true coefficient values lie outside their respective marginal
68\% credible intervals, even though the joint deviation of the coefficients, as
measured by the squared Mahalanobis distance \(D^2\), is typical of the 500
samples. The calibration function itself
is determined to better than 1\% in energy in the middle of the range and
to about 3\% at the ends, and its 95\% band contains the true function
over the full event energy range. The FD resolution is within its 68\%
interval.

\subsection{Coverage and bias}

\begin{figure}[tbp]
  \centering
  \includegraphics[width=\columnwidth]{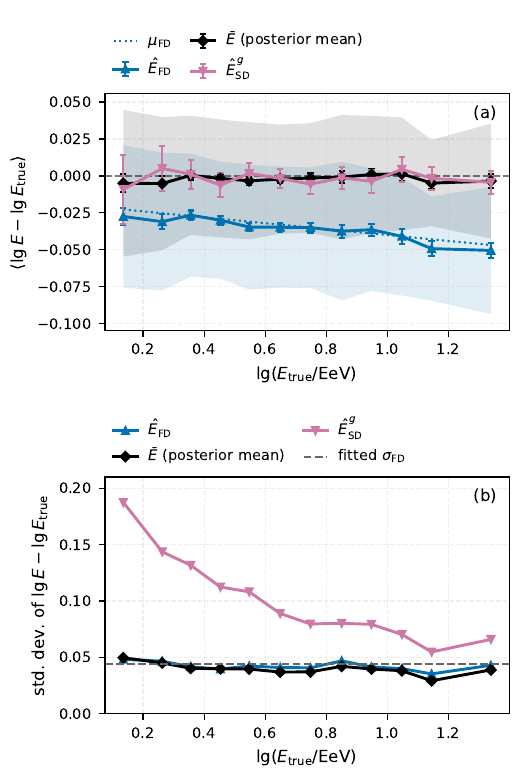}
  \caption{Accuracy of the event energies for the sample of
  Fig.~\ref{fig:ex1_corner}: mean (a) and standard deviation (b) of the
  difference between an estimate and the true energy, in bins of true
  energy. The estimates are the measured FD energy \(\Efd\), the posterior mean
  \(\bar{E}\) of the event energy with the population term divided out, and
  the SD energy \(\hat{E}_{\mathrm{SD}}^{\,g}\) converted to the true energy
  with
  the mean SD response and the fitted calibration
  (Section~\ref{sec:event_energies}). The bins are 0.1 wide in \(\lg E\), and
  the bins at both
  ends are merged to contain at least 50 events. The error bars in (a) are
  statistical, and the bands show the standard deviation. The dotted line in
  (a) is the known FD bias, and the dashed line in (b) is the fitted
  \(\sfd\).}
  \label{fig:ex1_event_energies}
\end{figure}

The result of one sample differs from the true values by chance, and from one
sample it is not possible to tell whether such a difference is a fluctuation or
an error of the method. We therefore repeat the fit on 500 independent samples
generated with the same true values, and test whether the posterior bands have
the nominal frequentist coverage and whether the fit is unbiased. At each
energy, the 68\% and 95\% bands are the central credible intervals of the
posterior of \(g\), and the coverage is the fraction of samples for which a band
contains the true calibration function. For
both the 68\% and the 95\% bands, the coverage agrees with the nominal
value within the binomial uncertainty at all energies
(Fig.~\ref{fig:ex1_coverage}). The distribution of \(D^2\) follows the
\(\chi^2\)
distribution with three degrees of freedom, \(\chi^2_3\), as expected if the
posterior of the coefficients is Gaussian and its width is correct. Over the 500
samples, the posterior medians of the coefficients and of the FD
resolution
differ from the true values by at most 0.10 posterior standard deviations
(Table~\ref{tab:model_components}), compared with a statistical uncertainty of
about
0.06 for the median of 500 samples. The fit therefore shows no significant bias.
A fit with the Gaussian residual distribution of Eq.~(\ref{eq:sd_residual}),
with the first two moments of the response, gives nearly the same calibration
and coverage (\ref{app:validation}).

\subsection{Event energies}
\label{sec:event_energies}

\begin{table}[tbp]
  \centering
  \footnotesize
  \begin{tabular}{@{}lrrrrr@{}}
    \toprule
    Fit & Samples & 68\% & 95\% & \(\langle D^2\rangle\) & bias \\
    \midrule
    Full model & 500 & 0.671 & 0.944 & 3.13 & 0.10 \\
    Full model, Gaussian residual & 500 & 0.679 & 0.948 & 3.05 & 0.08 \\
    Least squares, quadratic & 500 & 0.335 & 0.695 & 8.47 & 1.6 \\
    Least squares, constant offset & 500 & 0.081 & 0.157 & -- & -- \\
    Flat priors on latent energies & 100 & 0.289 & 0.595 & 10.6 & 1.8 \\
    SD cut, with \(\Psel\) & 200 & 0.688 & 0.936 & 3.05 & 0.15 \\
    SD cut, without \(\Psel\) & 200 & 0.112 & 0.267 & 88.5 & 8.1 \\
    \bottomrule
  \end{tabular}
  \caption{Coverage of the injected calibration function
  by the 68\% and 95\% bands averaged over \(0.2\le\lg E\le1.2\), mean
  Mahalanobis distance \(D^2\) of the coefficients from the true values, and
  bias of the
  coefficients, for the full model of Section~\ref{sec:model}, for
  least-squares fits, and for the model with one component removed. The bias
  is the median over the samples of the difference between the fitted and
  the true value in units of the posterior standard deviation (standard
  error for least squares), given for the coefficient of \((a,b,c)\) with
  the largest absolute value. All rows use the samples of Example 1. The
  full model uses the SD residual distribution \(K\) of the generator
  (\ref{app:synthetic}). The second row and the fits with one
  component removed use the Gaussian SD residual distribution with the binned SD
  response,
  for which the selection probability has a closed form, and the
  least-squares fits use its binned mean. The SD cut \(\xsd>0.48\) removes 15\%
  of
  the events. The expectation for a Gaussian posterior of correct width is 0.68,
  0.95, 3 and 0.}
  \label{tab:model_components}
\end{table}

The fit also gives a posterior for the true energy of each hybrid event. Here we
test whether the means of these posteriors agree with the true energies and how
precise they are (Fig.~\ref{fig:ex1_event_energies}). The same is tested for
events without
FD data, as in an analysis that uses only the SD energies, to show that the SD
response and the fitted calibration together restore the true energies.

The posterior of an event energy includes the population term, which acts
as a common prior on the true energies and pulls each event toward the bulk
of the sample. To remove this pull from the energy of an individual event, we
divide the posterior of each event by \(\ppop(x_i\mid\psi)\) after the fit,
which widens it by 2\% (\ref{app:validation}). The resulting posterior means
\(\bar{E}\) agree with the true energies within about 0.005 in \(\lg E\), i.e.\
1\% in energy, in all energy bins (Fig.~\ref{fig:ex1_event_energies}a), and
their standard
deviation around the true energies is about 6\% smaller than for the FD alone.

For an event without FD data, the SD energy is converted to the true energy
in two steps. The mean SD response from the simulation gives the simulated
energy \(y\), i.e.\ we solve \(y+\musd(y)=\xsd\). The inverse of the
calibration, fixed at its posterior median, then gives the
true energy \(x=g^{-1}(y)\). We denote this converted SD energy by
\(\hat{E}_{\mathrm{SD}}^{\,g}\). It agrees with the true
energies within the statistical uncertainty at all energies, and its
standard deviation is close to the SD resolution. The calibration uncertainty is
not included in this standard deviation, because the calibration is fixed at its
posterior median.

\subsection{Role of the model components}
\label{sec:model_components}

Table~\ref{tab:model_components} compares the full model with simpler approaches
and with versions of the model in which one component is removed. The simplest
approach is a least-squares fit of
\(g(x)-x\) to the difference between the SD and the FD energy of each event,
as a function of the FD energy. Before the fit, the FD energies are corrected
for the known FD bias, and the SD energies are converted to the simulated
energy scale by solving \(y+\musd(y)=\xsd\). Its coefficients are biased by up
to 1.6 standard errors, and its 68\% band contains the true calibration in only
34\% of the samples (Table~\ref{tab:model_components}). The reason is that both
measured
energies have a finite resolution, and the events come from a steep energy
distribution with a selection. The fit uses the measured FD energy, which
fluctuates around the true energy, as the independent variable. This
effect was also found in Ref.~\cite{Dembinski2016} for the calibration
curve of the Pierre Auger Observatory.

If the model contains the latent energies but the population
term is replaced
by independent flat priors on them, the coefficients are shifted in the same
direction and by a similar amount as in the least-squares fit
(Table~\ref{tab:model_components}). Without the population term, the fit does
not
account for the migration of events from
densely to sparsely populated energies (Section~\ref{sec:model}). The full
model, which includes the population term, has nominal coverage on these
samples (Table~\ref{tab:model_components}).

With a lower cut on the SD energy that removes 15\% of the events, the fit
recovers the calibration with nominal coverage when the selection
probability of
Eq.~(\ref{eq:selection_probability}) is included. Without it, the
coefficients are shifted by several posterior standard deviations. Near the cut,
only events with an upward fluctuation of the SD energy pass. Without the
selection probability, the fit attributes these fluctuations to the SD energy
scale.

\subsection{Order of the calibration function}
\label{sec:order}

We compared the constant, linear and quadratic calibration functions for 50
samples of 1500 events using the leave-one-out predictive density
(Section~\ref{sec:model}). These fits use the Gaussian SD residual distribution
of
Eq.~(\ref{eq:sd_residual}). The injected slope \(b\) was resolved in all
samples, but a curvature \(a\) of the same size was resolved in none. For
1500
events, the comparison therefore prefers the linear function. However, the
linear fit undercovers the true calibration, most strongly at the
ends of the energy range. At \(\lg E=0.2\), its 68\% band contains the
true calibration in only 40\% of the samples. The quadratic function has nominal
coverage for the same samples. Its curvature is not resolved by the data, but
the fit includes the uncertainty of the curvature, and this widens the band,
most at the ends of the energy range. Between \(\lg E=0.4\) and 1.2, where most
events are, the 68\% band
of the quadratic fit is 3 to 26\% wider than that of the linear fit, and at
the ends of the range it is 1.5 to 2.5 times wider.

 \section{Example 2: two primary species}
\label{sec:example2}

\begin{figure*}[tp]
  \centering
  \includegraphics[width=\textwidth]{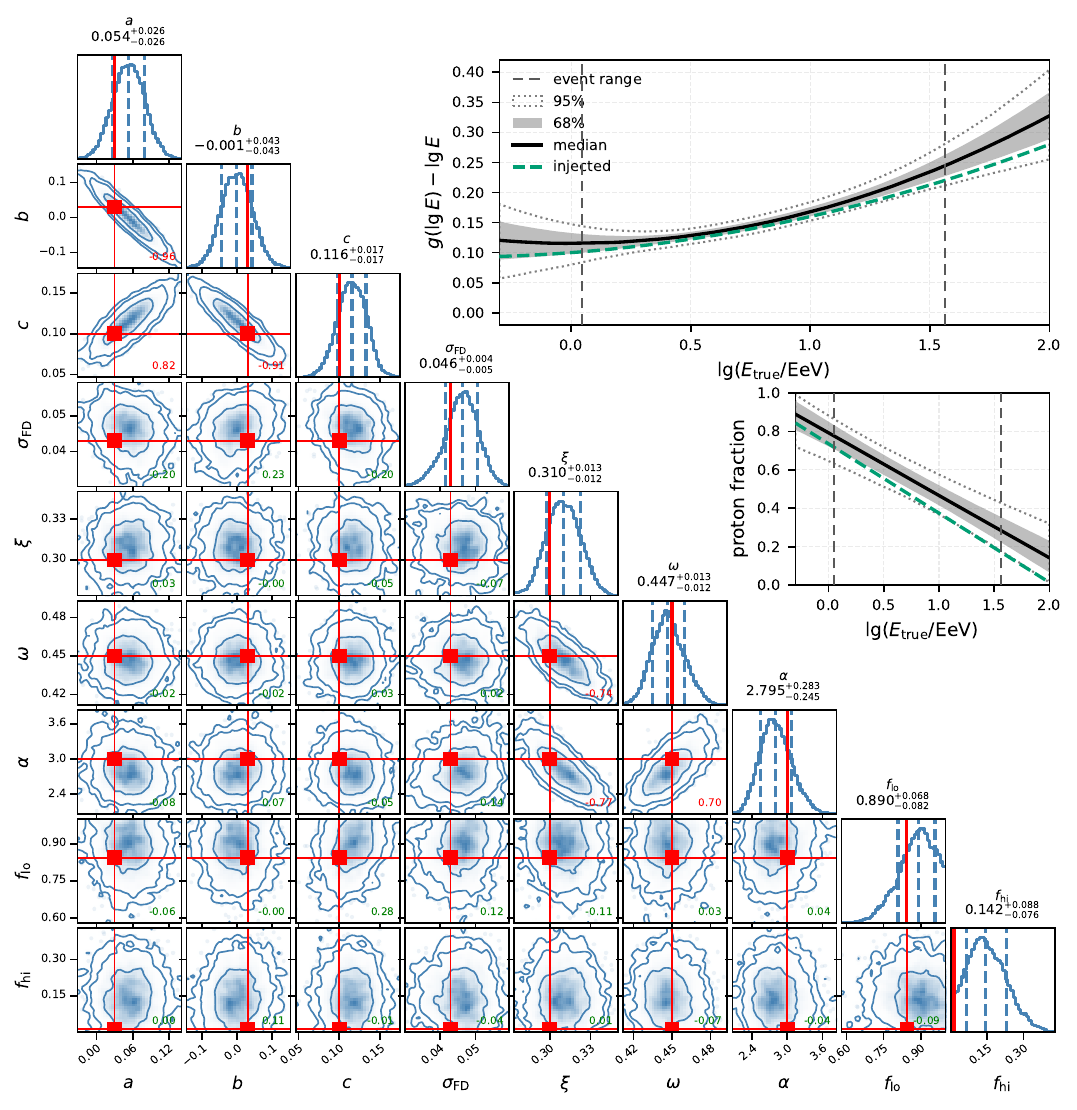}
  \caption{As Fig.~\ref{fig:ex1_corner} for one sample of
  Example 2 with two primary species. The proton fractions \(f_{\mathrm{lo}}\)
  and \(f_{\mathrm{hi}}\) at \(\lg E=-0.3\) and 2.0 are additional
  shared parameters. The lower inset shows the proton fraction against energy
  with
  its posterior median and bands and the injected fraction of this sample,
  which is drawn from the composition prior of width 0.10 per end point.}
  \label{fig:ex2_corner}
\end{figure*}

In the second example, both responses depend on the primary mass. The
sample is a mixture of protons and iron nuclei. The proton fraction
decreases linearly in \(\lg E\), on average from about 0.75 at the lowest to
about 0.3 at the highest event energies. The proton responses are the same as in
the first
example. For iron showers, the SD energy is higher by about 20\%
\cite{Fujisue2025ICRC}, and the FD energy is lower by about
5\%, because a
larger part of the energy goes into particles that do not produce fluorescence
light \cite{Abbasi2016FDspectrum} (Fig.~\ref{fig:detector_responses} and
\ref{app:synthetic}). The signs of these differences between the iron and the
proton biases follow the references, and their sizes are representative values
chosen for this study.
The calibration \(g\) is the same for both species. The fit sums the
likelihood of Eq.~(\ref{eq:event_density}) over the two species, with the
responses of each species known from simulation.

The primary of a hybrid event is unknown. For differences of this size between
the iron and the proton biases,
the composition and the calibration are almost degenerate, because both
change the mean SD energy. A difference between the iron and the proton SD
biases that is linear in energy, multiplied by a proton fraction that is also
linear in
energy, changes the mean SD energy by a quadratic function of \(x\), and
the quadratic calibration can absorb this change. The composition then
affects the data mainly through the width of the distribution of the SD
energies around the calibrated FD energies, which is larger for a mixture
than for one species.
Because of this degeneracy, we use an external constraint on the proton
fraction, as it could be obtained from a measurement of the depth of shower
maximum or from a published composition. The proton fraction is linear in \(\lg
E\)
and is parameterized by its values \(f_{\mathrm{lo}}\) and
\(f_{\mathrm{hi}}\) at \(\lg E=-0.3\) and 2.0, outside the event range on both
sides. Both have Gaussian priors with a width of 0.1 around 0.90 and
0.13,
truncated to \([0,1]\). The injected composition of
each sample is drawn from the same prior.

\subsection{One sample and coverage}

\begin{figure*}[tp]
  \centering
  \includegraphics[width=\textwidth]{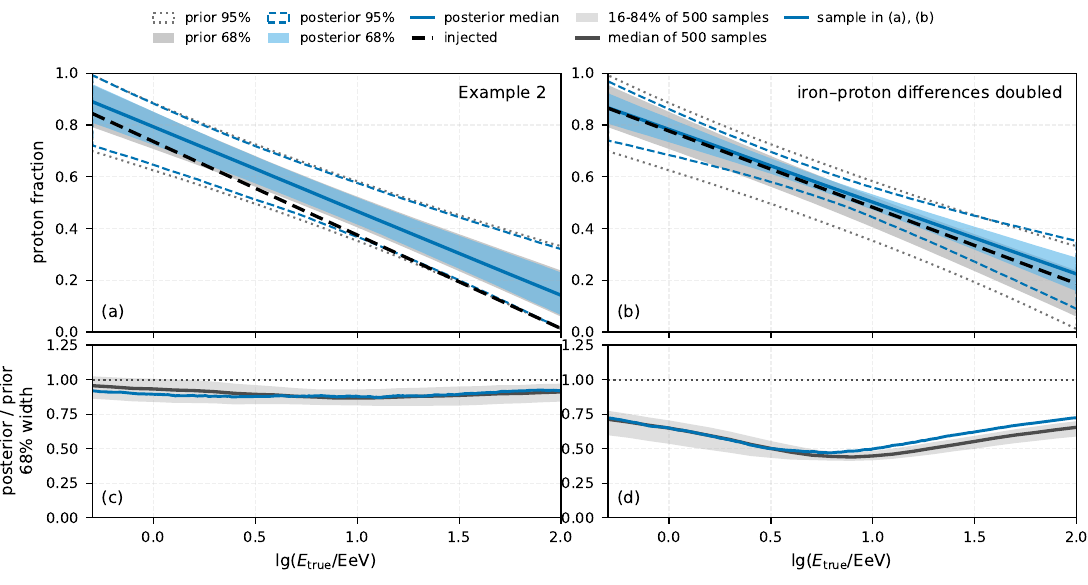}
  \caption{Proton fraction \(f_p\) in Example 2 (left) and in a variant with
  twice the differences between the iron and the proton biases (right). (a, b)
  Prior and
  posterior of \(f_p\) for one sample, with its injected value. The prior has
  a width of 0.10 at \(\lg E=-0.3\) and 2.0. (c, d) Ratio of the posterior to
  the prior 68\%
  width of \(f_p\) for the sample shown above and for 500
  samples (median and central 68\%). A ratio of one means that the data add
  nothing to the prior.}
  \label{fig:ex2_proton_fraction}
\end{figure*}

Figure~\ref{fig:ex2_corner} shows the posterior for the sample whose \(D^2\)
is the median over the 500 samples of this example. The injected calibration
coefficients and the FD
resolution are within their 68\% intervals, and the 95\% band of the
calibration function contains the injected function over the full event
energy range. In this sample, the injected value of \(f_{\mathrm{hi}}\)
is 0.01, about 1.2 prior standard deviations below the prior center and
close to the truncation at zero. Its posterior stays close to the prior,
and its 68\% interval does not contain the injected value.

For the 500 samples, the 68\% and 95\% bands of the calibration function contain
the injected function in 0.66 and 0.96 of the samples, which is nominal within
the statistical uncertainty, and the mean \(D^2\) of \((a,b,c)\) is 3.00, as
expected for three parameters if the posterior is Gaussian and its width is
correct. Over the samples, the coefficients agree
with the true values within 0.1 posterior standard deviations, and the FD
resolution is on average 2\% lower than the injected value. The posterior width
of the proton fraction is almost the same as the prior width
(Fig.~\ref{fig:ex2_proton_fraction}), i.e.\ the data add little information on
the
composition. Because the injected composition of each sample is drawn from the
prior of the fit, the coverage of the composition is nominal by construction.
The example shows that a correct composition constraint of this width is
sufficient to recover the calibration. On average, the posterior mean of the
proton fraction is 0.03 posterior
standard deviations above the injected value at both ends. With the
Gaussian SD residual distribution of Eq.~(\ref{eq:sd_residual}), the
posterior proton fraction is lower by 0.17 and 0.29 posterior standard
deviations at the low-energy and the high-energy end, while the
calibration changes by less than 0.04 standard deviations
(\ref{app:validation}). A likely reason is the upward tail of the proton
residuals, which the Gaussian does not describe and which the fit then
partly assigns to iron.

\subsection{Effect of the composition on the calibration}

\begin{figure}[tbp]
  \centering
  \includegraphics[width=\columnwidth]{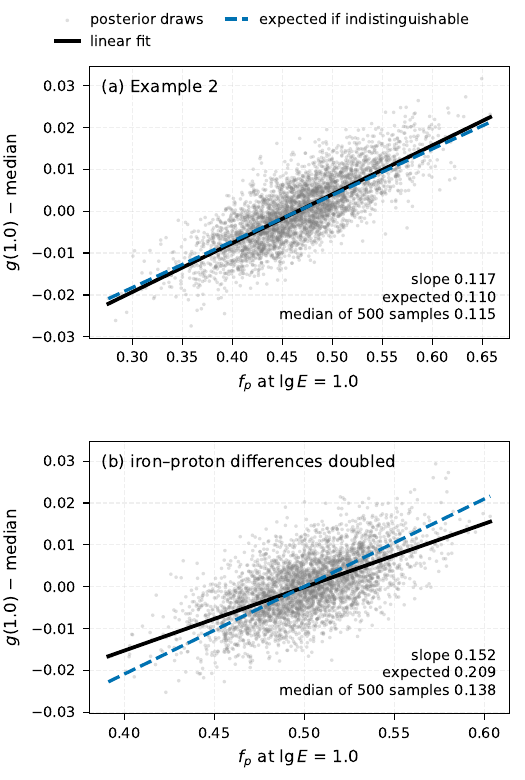}
  \caption{Posterior draws of the calibration function at
  \(\lg E=1\) against the proton fraction at the same energy for one sample
  of Example 2 (a) and one of a variant with twice the differences between the
  iron and the proton biases (b),
  with a linear fit to the draws and the dependence expected for a mixture
  whose species cannot be distinguished event by event. The numbers give the
  fitted slope, the expected slope and the median fitted slope over 500 samples,
  in \(\lg E\) per unit proton fraction; the text uses the slope of (a).}
  \label{fig:ex2_calib_vs_proton}
\end{figure}

Because the composition and the calibration both change the mean SD
energy, the composition uncertainty enters the calibration. For the posterior
draws of one sample, the calibration
function at a given energy changes linearly with the proton fraction at
the same energy (Fig.~\ref{fig:ex2_calib_vs_proton}). If the two species cannot
be
distinguished event by event, the fit keeps the mean SD energy of the
mixture fixed. The calibration then changes by
\(\Delta_{\mathrm{SD}}(g(x))-g'(x)\,\Delta_{\mathrm{FD}}(x)\) per unit
proton fraction, where \(\Delta_{\mathrm{SD}}\) and \(\Delta_{\mathrm{FD}}\) are
the iron bias minus the proton bias of the SD and the FD (\ref{app:synthetic}).
The slope fitted to the posterior draws, 0.117 in \(\lg E\) per unit proton
fraction, is close to the expected value of 0.110
(Fig.~\ref{fig:ex2_calib_vs_proton}a). An
uncertainty of 0.1 in the proton fraction therefore corresponds
to about 3\% in energy. In the sample of Fig.~\ref{fig:ex2_corner}, the
posterior uncertainty of the proton fraction at \(\lg E=1\) is 0.05. With
the fitted slope, this corresponds to 1.4\% in energy, while the total 68\%
uncertainty of the calibration at this energy is 1.8\%. In the posterior, the
calibration and the composition are correlated, and the calibration band is
wider than for a known composition. An analysis whose result depends on the
composition, such as a measurement
of the spectrum of one mass group, should therefore use the joint posterior
of the calibration and the mass fractions.

\subsection{Mass dependence of the responses and width of the prior}

The mass dependence of the responses has to be included. If the fit uses
the proton responses for all events, it cannot describe the mixed sample.
For ten samples, the mean \(D^2\) of the coefficients was 330, and the 95\% band
contained the injected calibration on average at only 6\% of the energies
between \(\lg E=0.2\) and 1.2, over which the coverage is averaged
(\ref{app:validation}). The FD resolution was overestimated by
50\%, because the fit absorbs the larger spread of the mixed SD energies
partly into a wider FD response.

If the iron and the proton biases differ strongly, the data become sensitive to
the composition event by event. In our proton--iron example, this required
differences twice as large as in Example 2 in both detectors. The two species
are then partly separated, the posterior of the proton fraction is up to a
factor of two narrower than its prior, the calibration has nominal coverage, and
it depends less on the proton fraction (Fig.~\ref{fig:ex2_calib_vs_proton}b).
For a realistic
composition with intermediate masses, whose responses overlap, we do not expect
a significant separation.

With the biases of Example 2 and a prior of width 0.2, the calibration has
nominal coverage at all energies, both with \(K\) and with its Gaussian
approximation. With \(K\), the posterior mean of the proton fraction is on
average within about 0.1 posterior standard deviations of the injected value.
With the Gaussian, it is lower by 0.21 and 0.36 posterior standard deviations at
the two ends, a larger shift toward iron than for the prior of width 0.1. A
composition constraint of width 0.2 is therefore sufficient for the calibration,
while the inferred composition depends on the description of the SD response.
 \section{Discussion and conclusions}
\label{sec:discussion}

We have described the energy cross-calibration of two detectors with a
Bayesian hierarchical model of the hybrid measurements, in which the true
energy of each event is a latent variable. We tested the model on
simulated hybrid data with an energy-dependent and asymmetric SD response
and a known FD bias. The calibration had nominal coverage for one species and
for a mixture of two. In a mixture, the composition and the calibration are
nearly degenerate, and the fit needs an external constraint on the proton
fraction. A Gaussian prior of width 0.1 or 0.2 on the proton fraction at the two
end points was sufficient for nominal coverage of the calibration. In our tests,
the following components of the model were needed for an
unbiased calibration. The latent energies with the population term remove
the bias of a least-squares fit between the measured energies. The
selection probability removes the bias due to a cut on the measured
energies, and the mass-dependent responses are needed if the sample
contains more than one species.

The result of the fit is the joint posterior of the calibration, the FD
resolution, the population parameters and, if present, the mass fractions.
An analysis of the SD data can propagate the calibration uncertainty in two
ways. It can use draws from this posterior, or it can include the hybrid
likelihood in its own model, so that the calibration is constrained
together with the physics parameters. One example is a spectrum analysis whose
likelihood is the product of a
binned likelihood for the SD events and the likelihood of
Eq.~(\ref{eq:complete_likelihood}) for the hybrid events, with the
calibration as a shared parameter.

The fit also gives a posterior for the true energy of each hybrid event,
which combines both measurements on the FD energy scale. With the
population term divided out, the standard deviation of its mean around the
true energy was about 6\% smaller than for the FD alone in the first
example (Section~\ref{sec:event_energies}). A latent true value with one
response per detector can also describe
other quantities that several detectors measure for the same shower, e.g.\
the depth of shower maximum or the arrival direction. Energy estimates from
radio antennas or air-Cherenkov detectors would enter as additional branches in
Fig.~\ref{fig:model_diagram}. These extensions remain to be tested.

In this study, the fits use the SD response with which the data were generated.
If a real SD response differs from its
simulation in resolution or shape, and not only in scale, the calibration
function cannot absorb this difference. The agreement between the
simulated and the real response therefore has to be validated for each
observatory.
The calibrated SD energies inherit the absolute FD energy scale, and its
systematic uncertainty has to be propagated separately, because it is not
part of the model. A Gaussian SD residual distribution with the first two
moments of the response gave nearly the same calibration and shifted the
inferred
composition toward iron by up to 0.36 posterior standard deviations
(Section~\ref{sec:example2} and \ref{app:validation}). For a real detector, the
residual distribution is taken from simulated showers, e.g.\ as binned moments
or a fitted mixture density. The statistical error of binned moments is common
to all hybrid events and does not decrease with their number. For two million
simulated events per species, it changed the coefficients by less than 0.04
posterior standard deviations (\ref{app:validation}).

For an application to real hybrid data, our tests give the following
guidance. The SD residual distribution should be taken from simulated
showers with its full shape if the composition is inferred, and a Gaussian
with the correct mean and width is sufficient for the calibration alone. A
cut on the measured energies enters through the selection probability of
Eq.~(\ref{eq:selection_probability}). For a mixed sample, the joint posterior of
the calibration and the mass fractions should be reported. The order of the
calibration function should be one higher than the order selected by the
leave-one-out comparison, because with 1500 events the curvature, although not
resolved by the data, was needed for nominal coverage at the ends of the energy
range.
A fit of 1500 events takes about 30 minutes for one species and about 50 minutes
for two (Section~\ref{sec:model}).

\section*{Acknowledgements}
We thank Hiroyuki Sagawa and the members of the Telescope Array
Collaboration for insightful comments. The authors acknowledge support from
Academia Sinica grants AS-GCS-113-M04 and AS-CDA-115-M01, and from the
National Science and Technology Council grant 113-2112-M-001-060-MY3. We
also acknowledge the use of computational resources provided by the
Academia Sinica Grid Computing Center (ASGC), which is supported by
Academia Sinica as a Core Facility (AS-CFII-114) and by the National
Science and Technology Council as a Core Computing Center
(NSTC 113-2740-M).

\FloatBarrier
\appendix
\makeatletter
\@addtoreset{figure}{section}
\@addtoreset{table}{section}
\makeatother
\section{Selection probability and the fixed FD energy scale}
\label{app:selection}

For the Gaussian residual of Eq.~(\ref{eq:sd_residual}), the reconstructed SD
energy of a shower with true energy \(x\) has the mean
\(m_{\mathrm{SD}}(x)=g(x)+\musd(g(x))\) and the standard deviation
\(s_{\mathrm{SD}}(x)=\sigsd(g(x))\). For a lower cut \(\xsd>s_{\min}\) on the SD
energy alone, the selection
probability of Eq.~(\ref{eq:selection_probability}) is a single Gaussian
tail integral,
\begin{equation}
  \Psel(x) = \overline{\Phi}\!\left(\frac{s_{\min}-m_{\mathrm{SD}}(x)}
                                {s_{\mathrm{SD}}(x)}\right),
  \qquad \overline{\Phi}=1-\Phi,
  \label{eq:sd_selection}
\end{equation}
which depends on the calibration through \(m_{\mathrm{SD}}\) and
\(s_{\mathrm{SD}}\). An additional lower cut \(\xfd>f_{\min}\) gives the
factor \(\overline{\Phi}((f_{\min}-x-\mufd(x))/\sfd)\). Although this factor
does not contain the calibration coefficients, it must be included. A cut on the
FD energy also changes the calibration, because it shifts the true energies of
the selected events, against which the SD energies are calibrated. A linear cut
\(u\,\xfd+v\,\xsd>s\) in the \((\xfd,\xsd)\) plane gives a similar closed
form, because \(u\,\xfd+v\,\xsd\) is Gaussian with the width
\((u^2\sfd^2+v^2s_{\mathrm{SD}}^2)^{1/2}\). A smooth efficiency enters the
integral of Eq.~(\ref{eq:selection_probability}) as a weight, in place of the
sharp boundary of the region \(\mathcal{S}\).

The FD bias \(\mufd(x)\) is fixed, because it cannot be determined together
with the calibration from hybrid data. For a constant \(\delta\), the
transformation
\begin{equation}
  \begin{aligned}
    x_i &\to x_i-\delta, & \mufd(x) &\to \mufd(x+\delta)+\delta, &
    \xi &\to \xi-\delta, \\
    b &\to b+2a\delta, & c &\to c+(1+b)\delta+a\delta^2 & &
  \end{aligned}
  \label{eq:scale_degeneracy}
\end{equation}
leaves the distributions of both measured energies unchanged. In the same way,
an FD bias that changes linearly with energy is degenerate with a linear
transformation of the latent energies. The FD simulation therefore defines the
energy scale, and the
absolute FD energy scale and its systematic uncertainty are not part of the
model.
 \section{Simulated hybrid data}
\label{app:synthetic}

\begin{figure*}[tp]
  \centering
  \includegraphics[width=\textwidth]{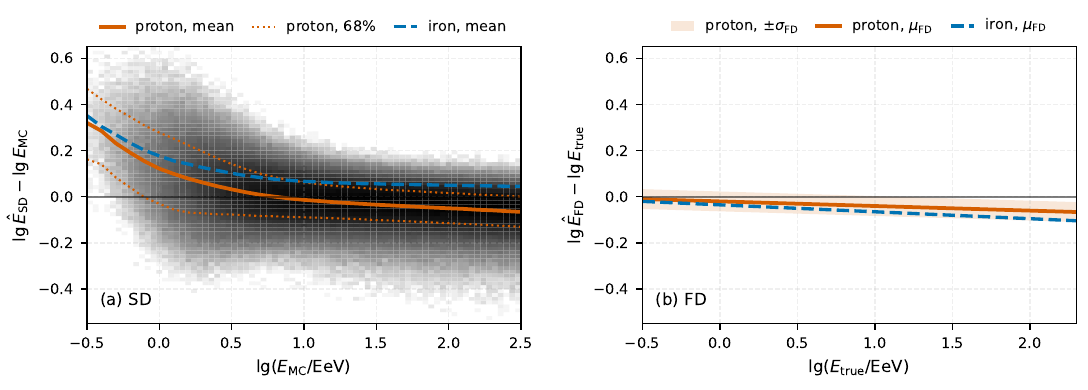}
  \caption{Detector responses used to generate the data. (a) Density of the SD
  residual \(r=\lg\Esd-\lg\Emc\) of selected simulated protons against the
  simulated energy (grey scale) with its binned mean (solid) and 68\% band
  (dotted), and the mean for iron used in Example 2 (dashed). (b) FD bias
  against the true energy for protons with the FD resolution as a band and
  for iron. Both FD biases are assumed to be known and are fixed in the fit.}
  \label{fig:detector_responses}
\end{figure*}

\subsection{Detector responses}

The SD response is a Gaussian with an exponential tail on each side. It is
described by four functions of the simulated energy \(y=\lg\Emc\), the mean
\(\beta(y)\) and the standard deviation \(\rho(y)\) of the residual and the
lengths \(t_{\mathrm{up}}(y)\) and \(t_{\mathrm{dn}}(y)\) of the upward and the
downward tail. Two effects are built in. Near the threshold of the array, only
few stations sample the shower. There the residual is wider, its mean is higher,
and the upward tail is longer. At high energies, the detector signal saturates,
and the downward tail is longer. With the logistic function
\(\Lambda(t)=(1+e^{-t})^{-1}\), the four functions are
\begin{equation}
  \begin{aligned}
    \beta(y) &= \beta_0 + \beta_1\,\Lambda\!\left(-\tfrac{y-y_0}{w_0}\right)
              + \beta_2\,(y-y_1), \\
    \rho(y) &= \rho_0 + \rho_1\,\Lambda\!\left(-\tfrac{y-y_0}{w_0}\right), \\
    t_{\mathrm{up}}(y) &= t_* + u_1\,\Lambda\!\left(-\tfrac{y-y_0}{w_0}\right),
    \\
    t_{\mathrm{dn}}(y) &= t_* + d_1\,\Lambda\!\left(\tfrac{y-y_d}{w_d}\right).
  \end{aligned}
  \label{eq:generator_functions}
\end{equation}
The constants are listed in Table~\ref{tab:generator}. They give a bias, a
resolution and tails of a plausible size for a surface array. The mean residual
is \(+0.14\) in \(\lg E\) at 0.3\,EeV, zero at 6\,EeV and \(-0.05\) at 100\,EeV,
and the standard deviation decreases from 0.20 to 0.07
(Fig.~\ref{fig:detector_responses}).

A residual is generated as
\begin{equation}
  r = \mu_0 + \sigma_0\,\varepsilon + e_{\mathrm{up}} - e_{\mathrm{dn}},
  \label{eq:two_tail_residual}
\end{equation}
where \(\varepsilon\) is a standard normal variable, and \(e_{\mathrm{up}}\) and
\(e_{\mathrm{dn}}\) are exponential variables with the means \(t_{\mathrm{up}}\)
and \(t_{\mathrm{dn}}\). The mean and the standard deviation of the Gaussian
part are chosen such that \(r\) has the mean \(\beta\) and the standard
deviation \(\rho\), i.e.\ \(\mu_0=\beta-t_{\mathrm{up}}+t_{\mathrm{dn}}\) and
\(\sigma_0^2=\rho^2-t_{\mathrm{up}}^2-t_{\mathrm{dn}}^2\). The skewness of the
residual is \(+0.10\) at the threshold, where the upward tail is longer, and
\(-0.70\) at the highest energies, where the downward tail is longer.

A generated event is kept with the probability
\begin{equation}
  P_{\mathrm{keep}}(y,r) =
  \Lambda\!\left(\frac{y-y_0}{w_\epsilon}\right)
  \Phi\!\left(\frac{y+r-y_{\mathrm{th}}}{w_{\mathrm{th}}}\right).
  \label{eq:generator_selection}
\end{equation}
The first factor is the trigger efficiency. It depends only on the energy and
therefore changes the number of events and leaves the distribution of the
residual unchanged. The second factor is a smooth threshold on the reconstructed
SD energy \(y+r\). It keeps upward fluctuations more often, so that near the
threshold the residuals of the kept events are shifted upward.

The FD energy of a shower with true energy \(x\) is
\(\xfd = x + \mufd(x) + \sfd\,\varepsilon\), with the bias
\(\mufd(x) = -0.03 - 0.02\,(x-0.5)\) and the resolution \(\sfd=0.043\), which is
10\% in energy.

For iron nuclei in Example 2, the mean SD residual is higher by
\(0.08+0.02\,(y-1)\), and the FD bias is lower by
\(0.02+0.01\,(x-0.5)\). At 10\,EeV, this is about 20\% in the SD energy and 6\%
in the FD energy. All other functions are the same as for protons.
The proton fraction is
\(f_p(x)=f_{\mathrm{lo}}
  +(f_{\mathrm{hi}}-f_{\mathrm{lo}})(x-x_{\mathrm{lo}})
  /(x_{\mathrm{hi}}-x_{\mathrm{lo}})\)
between \(x_{\mathrm{lo}}=-0.3\) and \(x_{\mathrm{hi}}=2.0\), limited to
\([0,1]\). For each sample, the end points are drawn from Gaussian priors with a
width of 0.10 around 0.90 at \(x_{\mathrm{lo}}\) and
0.133 at
\(x_{\mathrm{hi}}\), truncated to \([0,1]\). The species of each event is drawn
with this fraction, and both detectors observe the same species.

\subsection{Density of the SD response}

The fits need the density of the residual of the kept events. Before the
selection, the density of \(r\) is, with \(q=r-\mu_0\),
\begin{equation}
  \begin{gathered}
    K_0(r\mid y) =
    \frac{T(q,t_{\mathrm{up}})
      +T(-q,t_{\mathrm{dn}})}{t_{\mathrm{up}}+t_{\mathrm{dn}}},
    \\
    T(q,t) = \exp\!\left(\frac{\sigma_0^2}{2t^2}-\frac{q}{t}\right)
             \Phi\!\left(\frac{q}{\sigma_0}-\frac{\sigma_0}{t}\right).
  \end{gathered}
  \label{eq:two_tail_density}
\end{equation}
The selection multiplies it with the threshold factor,
\(K(r\mid y)=K_0(r\mid y)\,\Phi((y+r-y_{\mathrm{th}})/w_{\mathrm{th}})/Z(y)\).
The normalization \(Z(y)\) is the fraction of the residuals that pass the
threshold. With \(d=y+\mu_0-y_{\mathrm{th}}\) and
\(w_c^2=w_{\mathrm{th}}^2+\sigma_0^2\), it is
\begin{equation}
  \begin{split}
    Z(y) = {}& \Phi\!\left(\frac{d}{w_c}\right)
    + \frac{t_{\mathrm{up}}}{t_{\mathrm{up}}+t_{\mathrm{dn}}}\,
      e^{w_c^2/2t_{\mathrm{up}}^2+d/t_{\mathrm{up}}}\,
      \Phi\!\left(-\frac{d}{w_c}-\frac{w_c}{t_{\mathrm{up}}}\right) \\
    & - \frac{t_{\mathrm{dn}}}{t_{\mathrm{up}}+t_{\mathrm{dn}}}\,
      e^{w_c^2/2t_{\mathrm{dn}}^2-d/t_{\mathrm{dn}}}\,
      \Phi\!\left(\frac{d}{w_c}-\frac{w_c}{t_{\mathrm{dn}}}\right).
  \end{split}
  \label{eq:two_tail_norm}
\end{equation}
The fits use \(K\) as the SD residual distribution of
Eq.~(\ref{eq:event_density}), with the constants of each species.

\begin{table}[tbp]
  \centering
  \footnotesize
  \begin{tabular}{@{}llr@{}}
    \toprule
    Symbol & Meaning & Value \\
    \midrule
    \(\beta_0\) & residual mean at high energy & \(-0.02\) \\
    \(\beta_1\) & low-energy over-reconstruction & 0.12 \\
    \(\beta_2,\ y_1\) & high-energy drift, pivot & \(-0.03\), 1.0 \\
    \(\rho_0\) & high-energy resolution & 0.07 \\
    \(\rho_1\) & low-energy addition & 0.13 \\
    \(y_0,\ w_0\) & threshold transition & 0.30, 0.25 \\
    \(t_*\) & common tail length & 0.015 \\
    \(u_1\) & low-energy upward tail & 0.06 \\
    \(d_1\) & high-energy downward tail & 0.035 \\
    \(y_d,\ w_d\) & saturation transition & 0.90, 0.20 \\
    \(w_\epsilon\) & efficiency width & 0.20 \\
    \(y_{\mathrm{th}},\ w_{\mathrm{th}}\) & SD threshold & \(-0.20\), 0.15 \\
    \bottomrule
  \end{tabular}
  \caption{Constants of the SD response used to generate the data.
  Energies and residuals are in \(\lg E\).}
  \label{tab:generator}
\end{table}

\subsection{Binned SD response}

The fits use the residual distribution of the selected events,
Eqs.~(\ref{eq:two_tail_density}) and~(\ref{eq:two_tail_norm}). For the Gaussian
SD residual distribution, the fits use the binned SD response: the functions
\(\musd(y)\) and \(\sigsd(y)\) of Eq.~(\ref{eq:sd_residual}) are the mean and
the standard deviation of the selected residuals in bins of 0.1 in \(y\) from
\(-0.5\) to 2.5. The binned response is obtained from
two million simulated events per species in the range
\(-0.7\le y\le2.7\). The binned values agree with the moments of \(K\) within
0.016 in the mean and 0.010 in the width. In
Stan, they are represented by cubic B-splines, which are constant beyond
the outermost knots.

\ref{app:validation} compares fits with this binned response, with the moments
of \(K\) and with \(K\) itself.

\subsection{Hybrid samples}

The hybrid samples are generated independently.
The true energies of the 1500 events are drawn from the skew-normal
population \((\xi,\omega,\alpha)=(0.30,0.45,3.0)\), and the simulated
energy is \(y=g(x)\) for the injected calibration
\((a,b,c)=(0.03,0.03,0.10)\). For each event, an SD residual is drawn from
Eq.~(\ref{eq:two_tail_residual}) and accepted with the threshold
probability \(\Phi((y+r-y_{\mathrm{th}})/w_{\mathrm{th}})\). A rejected
residual is drawn again, so that the residuals follow the selected
distribution at each \(y\) exactly. The first factor of
Eq.~(\ref{eq:generator_selection}) depends only on \(y\). It is not applied
separately, because its effect on the energy distribution is included in the
skew-normal population from which the true energies are drawn. The FD energy is
generated with the FD response. In
Example~2, the end points of the proton fraction are drawn from their
priors for each sample, each event is a proton with the probability
\(f_p(x)\), and the responses of its species are used.
 \section{Implementation}
\label{app:implementation}

\subsection{Sampled coordinates}

The posteriors of \((a,b,c)\) are strongly correlated. For this reason, the
sampler uses the coefficients of polynomials that are nearly orthogonal on the
sample. With the mean
\(\bar{x}_{\mathrm{FD}}\) and the standard deviation \(s_{\mathrm{FD}}\) of
the measured FD energies and \(u=(x-\bar{x}_{\mathrm{FD}})/s_{\mathrm{FD}}\),
the calibration is written as
\begin{equation}
  g(x) = c_\perp + (s_{\mathrm{FD}}+b_\perp)\,u + a_\perp\,(u^2-1),
  \label{eq:orth}
\end{equation}
and each draw is transformed back with
\begin{equation}
  \begin{aligned}
    a &= \frac{a_\perp}{s_{\mathrm{FD}}^2}, \qquad
    b = \frac{b_\perp}{s_{\mathrm{FD}}} -
    \frac{2a_\perp\bar{x}_{\mathrm{FD}}}{s_{\mathrm{FD}}^2}, \\
    c &= c_\perp - a_\perp -
    \frac{(s_{\mathrm{FD}}+b_\perp)\,\bar{x}_{\mathrm{FD}}}{s_{\mathrm{FD}}}
         + \frac{a_\perp\bar{x}_{\mathrm{FD}}^2}{s_{\mathrm{FD}}^2}.
  \end{aligned}
  \label{eq:orth_inverse}
\end{equation}
For the linear calibration \(a_\perp=0\), and for the constant offset also
\(b_\perp=0\). The latent energies use the non-centered parameterization of
hierarchical models \cite{Papaspiliopoulos2007}, \(x_i=\xi+\omega z_i\), where
\(z_i\) follows the standard skew-normal density with shape \(\alpha\).

\subsection{Priors}

With the mean \(\bar{x}_{\mathrm{SD}}\) of the measured SD energies and the mean
\(\mu_{\mathrm{pop}}\) and standard deviation \(\sigma_{\mathrm{pop}}\) of the
population, given below, the priors are
\begin{equation}
  \begin{aligned}
    a_\perp &\sim \Nn(0,\,0.02),\quad -0.05\le a_\perp\le0.15, \\
    b_\perp &\sim \Nn(0,\,0.05), \\
    c_\perp &\sim \Nn(\bar{x}_{\mathrm{SD}},\,0.5\,s_{\mathrm{FD}}), \\
    \mu_{\mathrm{pop}} &\sim \Nn(\bar{x}_{\mathrm{FD}},\,0.5\,s_{\mathrm{FD}}),
    \\
    \sigma_{\mathrm{pop}} &\sim
    \Nn(s_{\mathrm{FD}},\,0.3\,s_{\mathrm{FD}}),\quad \omega>0, \\
    \alpha &\sim \Nn(\alpha_0,\,1),\quad \alpha\ge1, \\
    \sfd &\sim \Nn^{+}(0,\,0.5\,s_{\mathrm{FD}}),\quad \sfd\ge0.005,
  \end{aligned}
  \label{eq:priors}
\end{equation}
where \(\Nn^{+}\) is a Gaussian truncated to positive values. With
\(\delta=\alpha(1+\alpha^2)^{-1/2}\), the mean and the standard deviation
of the skew-normal distribution are
\(\mu_{\mathrm{pop}}=\xi+\omega\,\delta\sqrt{2/\pi}\) and
\(\sigma_{\mathrm{pop}}=\omega\,(1-2\delta^2/\pi)^{1/2}\). The priors on the
population are therefore centered on the mean and the standard deviation of the
measured FD energies. The coefficient \(c_\perp\) is the value of \(g\) at the
mean FD energy for \(a_\perp=0\), and its prior is centered on the mean measured
SD energy. The value \(\alpha_0\) is
obtained from a skew-normal fit to the FD energies of the sample and is at
least 1. In Example 2, the FD resolution has an additional upper bound of
0.1, and the proton fractions at both ends of the energy range have the
truncated Gaussian priors of \ref{app:synthetic}. The priors on \(a_\perp\) and
\(b_\perp\) are about ten times wider than their posteriors for 1500 events and
narrow the posteriors by less than 1\%.

The bound \(\alpha\ge1\) excludes a second posterior mode with a nearly
symmetric population, whose log posterior (natural logarithm) is several hundred
lower than that of the mode that contains the true values. The bound does not
change the result as long as the true
population is skewed toward high energies, as it is for a falling spectrum.

\subsection{Sampling and diagnostics}

Each fit uses four chains with 1000 warm-up and 1000 sampling iterations,
a target acceptance rate of 0.99 and a maximum tree depth of 12. The latent
energies are initialized at the FD energies corrected for the known FD
bias. In this way, the chains avoid a mode at large \(\sfd\), whose log
posterior is lower by several hundred than at the mode that contains the true
values. A chain started
at the center of the population sometimes remained in this mode. Chains
with a median log posterior lower by more than 300 than that of the best chain
or
with a median \(\sfd\) above 0.1 are removed. In the fits of Example 1, all
chains were kept, there were no divergent transitions, and the potential
scale reduction factor of \((a,b,c)\) was below 1.008. In the 1500 fits of
Example 2 (500 samples for each of the three settings of
Section~\ref{sec:example2}), there were no divergent transitions. The potential
scale reduction factor was below 1.025 in all fits and above 1.01 in 9 of them.
In 5 fits, one or two chains were removed by the criterion on the log posterior.

\subsection{Predictive comparison of calibration orders}

For the comparison of calibration orders, the predictive density of event
\(i\) for posterior draw \(s\) of model \(M\) is
\begin{equation}
  p_M^{(s)}(\hat{x}_{\mathrm{FD},i},\hat{x}_{\mathrm{SD},i}) =
  \int \ppop\!\left(x\mid\psi^{(s)}\right)\,
  \ell_{i,M}^{(s)}(x)\,dx.
  \label{eq:loo_density}
\end{equation}
It is calculated with adaptive 24-node Gauss--Hermite quadrature for 1000 of the
4000 posterior draws and converted to leave-one-out densities with
Pareto-smoothed
importance sampling \cite{Vehtari2017LOO}. For two calibration orders, let
\(d_i\) be the difference of the leave-one-out log densities of event \(i\). The
total difference is \(\sum_i d_i\), and its standard error is \(\sqrt{N}\) times
the standard deviation of the \(d_i\) \cite{Vehtari2017LOO}. The additional term
of the higher order is called resolved if the total difference is larger than
twice its standard error (Section~\ref{sec:model}).
 \section{Validation with repeated samples}
\label{app:validation}

For the coverage studies of Sections~\ref{sec:example1}
and~\ref{sec:example2}, many independent simulated samples with the same
settings are fitted. This appendix defines the distance \(D^2\) and the coverage
and describes additional checks of statements in the main text.

\subsection{Mahalanobis distance and coverage}

If the joint posterior of \((a,b,c)\) is close to Gaussian, the distance between
the posterior and the true values is described by the Mahalanobis distance
\begin{equation}
  D^2 = (\theta_0-\bar\theta)^{\mathsf T}\,\Sigma^{-1}\,(\theta_0-\bar\theta),
  \qquad \theta=(a,b,c),
  \label{eq:d2}
\end{equation}
where \(\theta_0\) are the injected values, \(\bar\theta\) is the posterior
mean and \(\Sigma\) the posterior covariance. For a Gaussian posterior of
correct width, \(D^2\) follows a \(\chi^2\) distribution with three degrees of
freedom, independent of the basis of the quadratic function. Its
distribution over the samples also tests the Gaussian approximation.

The coverage of Section~\ref{sec:example1} is evaluated at 21 true energies from
\(-0.2\) to 1.8 in \(\lg E\). The quoted values are averages over the points in
\(0.2\le\lg E\le1.2\), i.e.\ 1.6 to 16\,EeV, where most events are.

\subsection{Gaussian residual distribution and binned SD response}

The fits of Sections~\ref{sec:example1} and~\ref{sec:example2} use the SD
residual distribution \(K\) of the generator (\ref{app:synthetic}). We
also fitted the same samples with the Gaussian SD residual distribution of
Eq.~(\ref{eq:sd_residual}), which uses only the first two moments of the
response. The posterior medians of the coefficients in the two fits are
strongly correlated over the samples (\(r\ge0.98\)). We give their mean
difference, the fit with the Gaussian minus the fit with \(K\), in units of the
posterior standard deviation. In Example 1,
the difference is \(0.034\pm0.005\) for \(c\), below 0.01 for \(a\) and
\(b\), and \(-0.03\pm0.02\) for the FD resolution. In Example 2, it is at
most 0.04 for the coefficients and \(-0.06\pm0.01\) for the FD resolution.
With the Gaussian, the posterior widths are 1 to 2\% larger. The coverage of the
68\% and 95\% bands is 0.679 and 0.948 in Example 1 and 0.660 and 0.948 in
Example 2, the same as with \(K\) within the binomial uncertainty of 500
samples. The inferred composition is more sensitive to the shape of the SD
residual distribution. The posterior proton fractions at the low-energy and the
high-energy end are lower by \(0.167\pm0.004\) and \(0.288\pm0.006\)
standard deviations with the Gaussian. Over the 500 samples, the mean
offset of the posterior proton fraction from the injected value is then
\(-0.12\) and \(-0.25\) standard deviations, compared with 0.03 for both
ends with \(K\). For a response with heavier tails, or when the composition is
inferred, the residual distribution should describe the tails, e.g.\ with one of
the densities named in Section~\ref{sec:responses}.

For the Gaussian SD residual distribution, the SD response enters the fit as the
binned
mean and standard deviation of the simulated residuals, interpolated with
cubic B-splines (\ref{app:synthetic}). The binned response is the same in every
fit. Its statistical fluctuation is therefore common to all fits and acts as a
systematic shift, which does not average out over the hybrid samples. We
refitted the 500 samples of
Example 1 with the moments of \(K\) instead of the binned response. The coverage
was the same, 0.679 and 0.946, and the
coefficients changed by less than 0.04 posterior standard deviations. For
the size of the simulated sample used here, two million events per
species, the statistical error of the binned response is therefore small
compared with the
statistical uncertainty of the calibration.
The binned response is defined only in the range of the simulated energies, and
the
spline is constant outside this range. Events beyond this range, as in 28
samples of Example 1 (\ref{app:synthetic}), are described only by this constant
continuation.

\subsection{Event energies without the population term}

The posterior of an event energy includes the population term, which pulls
each event toward the bulk of the sample. This shrinkage can be removed
after the fit by dividing the posterior of each event by
\(\ppop(x_i\mid\psi)\) for each posterior draw of \(\psi\). In the
sample of
Fig.~\ref{fig:ex1_corner}, the mean posterior width of the event energies
increases from 0.0396 to 0.0403 in \(\lg E\), i.e.\ by 2\%.

\subsection{The FD resolution}

The FD resolution is fitted together with the calibration. For the 500
samples of Example 1, its 68\% interval contains the injected value of
0.043 in 0.706 of the samples, with a median bias of 0.0002. For two
species, it is on average 2\% lower than the injected value. Its 68\%
interval contains the true value in 0.68 of the samples for the biases of
Example 2 and in 0.67 for twice the differences between the iron and the proton
biases.

\FloatBarrier
\bibliographystyle{elsarticle-num}
\bibliography{references}

\begin{thebibliography}{10}
\expandafter\ifx\csname url\endcsname\relax
  \def\url#1{\texttt{#1}}\fi
\expandafter\ifx\csname urlprefix\endcsname\relax\def\urlprefix{URL }\fi
\expandafter\ifx\csname href\endcsname\relax
  \def\href#1#2{#2} \def\path#1{#1}\fi

\bibitem{Leszczynska2023ICRC}
A.~Leszczynska, A.~Coleman, M.~Plum, D.~Soldin, A multi-detector {EAS}
  reconstruction framework for {IceCube}, in: Proc. 38th Int. Cosmic Ray Conf.
  (ICRC 2023), Vol. 444 of PoS(ICRC2023), 2023, p. 366.
\newblock \href {https://doi.org/10.22323/1.444.0366}
  {\path{doi:10.22323/1.444.0366}}.

\bibitem{Kawai2008TA}
H.~Kawai, et~al., Telescope {Array} experiment, Nucl. Phys. B Proc. Suppl.
  175-176 (2008) 221--226.
\newblock \href {https://doi.org/10.1016/j.nuclphysbps.2007.11.002}
  {\path{doi:10.1016/j.nuclphysbps.2007.11.002}}.

\bibitem{Aab2015Auger}
A.~Aab, et~al., The {Pierre Auger} cosmic ray observatory, Nucl. Instrum. Meth.
  A 798 (2015) 172--213.
\newblock \href {http://arxiv.org/abs/1502.01323} {\path{arXiv:1502.01323}},
  \href {https://doi.org/10.1016/j.nima.2015.06.058}
  {\path{doi:10.1016/j.nima.2015.06.058}}.

\bibitem{AbuZayyad2013TAspectrum}
T.~Abu-Zayyad, et~al., The cosmic ray energy spectrum observed with the
  {Surface Detector} of the {Telescope Array} experiment, Astrophys. J. Lett.
  768 (2013) L1.
\newblock \href {http://arxiv.org/abs/1205.5067} {\path{arXiv:1205.5067}},
  \href {https://doi.org/10.1088/2041-8205/768/1/L1}
  {\path{doi:10.1088/2041-8205/768/1/L1}}.

\bibitem{Ivanov2014CORSIKA}
T.~Abu-Zayyad, et~al., {CORSIKA} simulation of the {Telescope Array} {Surface
  Detector}, Astropart. Phys. 56 (2014) 26--37.
\newblock \href {http://arxiv.org/abs/1403.0644} {\path{arXiv:1403.0644}},
  \href {https://doi.org/10.1016/j.astropartphys.2014.03.004}
  {\path{doi:10.1016/j.astropartphys.2014.03.004}}.

\bibitem{Dembinski2016}
H.~P. Dembinski, B.~K\'egl, I.~C. Mari\c{s}, M.~Roth, D.~Veberi\v{c}, A
  likelihood method to cross-calibrate air-shower detectors, Astropart. Phys.
  73 (2016) 44--51.
\newblock \href {http://arxiv.org/abs/1503.09027} {\path{arXiv:1503.09027}},
  \href {https://doi.org/10.1016/j.astropartphys.2015.08.001}
  {\path{doi:10.1016/j.astropartphys.2015.08.001}}.

\bibitem{Auger2020spectrumPRD}
A.~Aab, et~al., Measurement of the cosmic-ray energy spectrum above
  $2.5\times10^{18}$~{eV} using the {Pierre Auger Observatory}, Phys. Rev. D
  102 (2020) 062005.
\newblock \href {http://arxiv.org/abs/2008.06486} {\path{arXiv:2008.06486}},
  \href {https://doi.org/10.1103/PhysRevD.102.062005}
  {\path{doi:10.1103/PhysRevD.102.062005}}.

\bibitem{Fuller1987}
W.~A. Fuller, Measurement Error Models, Wiley, New York, 1987.

\bibitem{Carroll2006}
R.~J. Carroll, D.~Ruppert, L.~A. Stefanski, C.~M. Crainiceanu, Measurement
  Error in Nonlinear Models: A Modern Perspective, 2nd Edition, Chapman \&
  Hall/CRC, 2006.

\bibitem{Azzalini2005}
A.~Azzalini, The skew-normal distribution and related multivariate families,
  Scand. J. Statist. 32~(2) (2005) 159--188.
\newblock \href {https://doi.org/10.1111/j.1467-9469.2005.00426.x}
  {\path{doi:10.1111/j.1467-9469.2005.00426.x}}.

\bibitem{Carpenter2017Stan}
B.~Carpenter, A.~Gelman, M.~D. Hoffman, D.~Lee, B.~Goodrich, M.~Betancourt,
  M.~Brubaker, J.~Guo, P.~Li, A.~Riddell, Stan: A probabilistic programming
  language, J. Stat. Softw. 76~(1) (2017).
\newblock \href {https://doi.org/10.18637/jss.v076.i01}
  {\path{doi:10.18637/jss.v076.i01}}.

\bibitem{HoffmanGelman2014}
M.~D. Hoffman, A.~Gelman, The {No-U-Turn} sampler: Adaptively setting path
  lengths in {Hamiltonian Monte Carlo}, J. Mach. Learn. Res. 15 (2014)
  1593--1623.
\newblock \href {http://arxiv.org/abs/1111.4246} {\path{arXiv:1111.4246}}.

\bibitem{Vehtari2017LOO}
A.~Vehtari, A.~Gelman, J.~Gabry, Practical {Bayesian} model evaluation using
  leave-one-out cross-validation and {WAIC}, Statistics and Computing 27~(5)
  (2017) 1413--1432.
\newblock \href {https://doi.org/10.1007/s11222-016-9696-4}
  {\path{doi:10.1007/s11222-016-9696-4}}.

\bibitem{Fujisue2025ICRC}
K.~Fujisue, Evaluation of the systematic uncertainties of the cosmic ray energy
  spectrum measured by the {Telescope Array} surface detector array, in: Proc.
  39th Int. Cosmic Ray Conf. (ICRC 2025), Vol. 501 of PoS(ICRC2025), 2025, p.
  259.
\newblock \href {https://doi.org/10.22323/1.501.0259}
  {\path{doi:10.22323/1.501.0259}}.

\bibitem{Abbasi2016FDspectrum}
R.~U. Abbasi, et~al., The energy spectrum of cosmic rays above $10^{17.2}$~{eV}
  measured by the fluorescence detectors of the {Telescope Array} experiment in
  seven years, Astropart. Phys. 80 (2016) 131--140.
\newblock \href {http://arxiv.org/abs/1511.07510} {\path{arXiv:1511.07510}},
  \href {https://doi.org/10.1016/j.astropartphys.2016.04.002}
  {\path{doi:10.1016/j.astropartphys.2016.04.002}}.

\bibitem{Papaspiliopoulos2007}
O.~Papaspiliopoulos, G.~O. Roberts, M.~Sk\"{o}ld, A general framework for the
  parametrization of hierarchical models, Stat. Sci. 22~(1) (2007) 59--73.
\newblock \href {https://doi.org/10.1214/088342307000000014}
  {\path{doi:10.1214/088342307000000014}}.

\end{thebibliography}

\end{document}